\documentclass[aps,prl,twocolumn,superscriptaddress,amsmath,amssymb,longbibliography]{revtex4-2}
\usepackage{graphicx}
\usepackage{bm}
\usepackage{xcolor}
\usepackage[colorlinks=true,linkcolor=blue,citecolor=blue,urlcolor=blue]{hyperref}

\newcommand{\bG}{\mathbf{G}}
\newcommand{\br}{\mathbf{r}}

\begin{document}

\title{Quasinormal modes, regularized quasinormal modes and quantum commutators from ordinary FDTD simulations}

\author{Stephen Hughes}
\affiliation{Department of Physics, Engineering Physics and Astronomy, Queen's University, Kingston, Ontario K7L 3N6, Canada}
\date{\today}

\begin{abstract}
Quasinormal modes (QNMs) describe open optical cavities and, once quantized, enable \textit{ab initio} quantum optics models. Their use is limited by specialized frequency-domain solvers and by the regularized fields that the quantized theory requires. We show that ordinary finite-difference time-domain (FDTD) simulations remove both limitations. A single dipole run yields the normalized QNMs, by harmonic inversion and Green-function residues, without an eigensolver or a normalization integral, and two short background runs per mode give the regularized QNMs at all frequencies. We verify the approach against exact solutions in one dimension and for a dielectric sphere, and apply it to photonic-crystal cavities in a 3D slab, including one coupled to an open waveguide. The regularized QNMs give the QNM commutator and the waveguide $\beta$ factor. For an L3 cavity, the quantized theory reproduces the classical Purcell factor to $0.4\%$, with no adjustable parameters.
\end{abstract}

\maketitle

Optical quasinormal modes (QNMs), the source-free solutions of Maxwell's equations with outgoing boundary conditions and complex eigenfrequencies $\tilde\omega_\mu=\omega_\mu-i\gamma_\mu$, are arguably the most important development in the modeling of open optical cavities~\cite{Lai1990PRA,Leung1994PRA,Muljarov2010EPL,Kristensen2012OL,Sauvan2013PRL,Kristensen2014ACS,Lalanne2018LPR,Kristensen2020AOP,Sun2026PRL}. A few QNMs accurately describe the response of dielectric, metallic and hybrid resonators, from photonic-crystal cavities to plasmonic dimers. They also underpin the first \textit{ab initio} quantum theory of open-cavity quantum optics, in which quantized QNMs~\cite{Franke2019PRL,Franke2020PRR} describe lossy and leaky cavities, multimode and broadband interactions, and ultrastrong coupling~\cite{Ren2022ACS,Gustin2025PRL,Gustin2026LSA}, including coupled resonators 
with retardation~\cite{CoupledQNM2026PRAL,CorrQNM2026PRA}.

Two difficulties limit the use of QNMs. First, they live in complex frequency space, and, for general structures, are obtained with frequency-domain eigensolvers or pole searches, mostly finite-element methods~\cite{Bai2013OE,Yan2018PRB,Lalanne2019JOSAA,Binkowski2020JCP}, where pole searches typically require an initial guess for each mode. These suit compact (often plasmonic) resonators but become cumbersome, mainly through memory, for large three-dimensional structures such as photonic-crystal slab cavities, with many holes, perfectly matched layers (PMLs) and high-$Q$ poles. The method of choice for general nanophotonic structures is instead the finite-difference time-domain (FDTD) method~\cite{Taflove2005,Oskooi2010CPC}.
Previous FDTD QNM approaches use a real-frequency mode field, valid only for an isolated resonance~\cite{Ge2014OL,Kristensen2015PRA}, while harmonic inversion of FDTD signals~\cite{Mandelshtam1997JCP,Harminv} gives only resonance frequencies and $Q$ factors, not QNMs.

Second, rigorous quantum optics cannot be done with the bare QNMs alone. The quantized theory \emph{requires} the regularized QNMs~\cite{Franke2019PRL,Franke2020PRR,Gustin2026LSA,MeinersFuchs2026arXiv}, the QNM fields propagated outside the resonator at real frequency~\cite{Ge2014NJP,Ren2020PRB}; they define the QNM commutators, and hence the photon operators, and enter all input--output and bath quantities. They are also needed for any few-mode quantity far from the resonator, where the bare QNMs diverge. 
They are obtained with Dyson-equation solvers~\cite{Ge2014NJP,Franke2023PRA} or near-field-to-far-field transformations~\cite{Ren2020PRB}, each complicated and tedious, and are the hardest part of all quantized-QNM calculations. Both difficulties are most acute for cavities coupled to waveguides, 
 the building blocks of integrated quantum photonics. 
The QNM then grows exponentially along the guide, so its spatial normalization diverges~\cite{Kristensen2014OL}, and the fraction of emission into the guide ($\beta$ factor) has required calculations outside the QNM description, although quantized-QNM theories for such structured environments are now available~\cite{MeinersFuchs2026arXiv}.

In this Letter we show that ordinary FDTD simulations, 
run with any standard FDTD engine, 
not only remove these difficulties but provide a simple, efficient, and general route to normalized QNMs and their quantum properties.
The physical idea is that after a short dipole pulse only the QNMs remain, each decaying at its complex frequency, and that the polarization current of a single QNM, radiating into the background with the resonator removed, gives its regularized field.%

The key features are:
(i) A single dipole-excited run gives the QNM poles and normalized QNMs, from harmonic inversion of the \emph{ringdown} (the freely decaying field after the pulse) and its residues, with no eigensolver or normalization integral; it thus applies unchanged to waveguide-coupled cavities, and one run covers $Q$ from a few to several thousand.
(ii) An on-the-fly modal projector gives the QNM field in the resonator, and two short background runs per mode, driven by the QNM polarization current, perform the Dyson integral at all frequencies at once, giving the regularized QNMs.
(iii) From these we obtain the QNM commutator $S_{\mu\mu}=[\tilde a_\mu,\tilde a_\mu^\dagger]$, which normalizes the QNM photon operators and hence the Fock states of lossy, open cavities; for a photonic-crystal L3 cavity (three missing holes), $S_{\mu\mu}=1.0004$, and the quantized QNM theory recovers the classical Purcell factor to $0.4\%$.
(iv) For a cavity coupled to an open W1 waveguide (one missing row of holes), the regularized-QNM flux splits into output channels and gives the waveguide $\beta$ factor ($0.70$, versus $0.71$ from the poles) with no adjustable parameters.
Each step is verified against analytic (one-dimensional, Mie) and numerically exact (converged direct FDTD) results.

\textit{QNMs from a dipole ringdown.}---With $e^{-i\omega t}$, we define the Green function by $\nabla\times\nabla\times\bG-(\omega^2/c^2)\varepsilon\bG=(\omega^2/c^2)\mathbf I\delta(\br-\br')$, so that a dipole $\mathbf d$ at $\br_0$ radiates $\mathbf E=\bG\cdot\mathbf d/\varepsilon_0$. Near the resonator,
\begin{equation}
\bG(\br,\br';\omega)\simeq\sum_\mu A_\mu(\omega)\tilde{\mathbf f}_\mu(\br)\tilde{\mathbf f}_\mu(\br'),\quad A_\mu=\frac{\omega}{2(\tilde\omega_\mu-\omega)}, \label{eq:Gqnm}
\end{equation}
so the residue of $\bG$ at $\tilde\omega_\mu$ is the dyad (outer product) $\mathbf R_\mu(\br,\br')=-(\tilde\omega_\mu/2)\tilde{\mathbf f}_\mu(\br)\tilde{\mathbf f}_\mu(\br')$. A dipole pulse $\mathbf d=d\,\hat{\mathbf n}_d$ at $\br_0$ excites all QNMs within its bandwidth that have a field component along $\hat{\mathbf n}_d$ at $\br_0$; once it has switched off, the field components $E_j(t)=\hat{\mathbf n}_j\cdot\mathbf E(\br_j,t)$ at a few monitors are a sum of damped exponentials, $E_j(t)=\sum_\mu c_{\mu j}e^{-i\tilde\omega_\mu t}$, with $c_{\mu j}\propto d(\tilde\omega_\mu)\,\hat{\mathbf n}_j\cdot\mathbf R_\mu(\br_j,\br_0)\cdot\hat{\mathbf n}_d$.

 We obtain the poles by harmonic inversion~\cite{Mandelshtam1997JCP}, fitting the ringdown as a sum of damped oscillations with the matrix-pencil method~\cite{Hua1990IEEE,Sarkar1995APM}, a numerically stable form of Prony's method.
All complex frequencies follow at once from a small eigenvalue problem, with no initial guesses, and the amplitudes $c_{\mu j}$ from a least-squares fit with the poles fixed [End Matter A].

Since the same dipole excites each mode and records its ringing, the residue at the source is proportional to the square of the mode there, and, for a source of known strength, gives the normalized mode directly,
\begin{equation}
\tilde f_\mu(\br_0)^2=-\frac{2R_\mu(\br_0,\br_0)}{\tilde\omega_\mu},\quad \tilde{\mathbf f}_\mu(\br)=\tilde f_\mu(\br_0)\frac{\mathbf R_\mu(\br,\br_0)\cdot\hat{\mathbf n}_d}{R_\mu(\br_0,\br_0)}, \label{eq:norm}
\end{equation}
with $\tilde f_\mu(\br_0)=\hat{\mathbf n}_d\cdot\tilde{\mathbf f}_\mu(\br_0)$ and $R_\mu(\br_0,\br_0)=\hat{\mathbf n}_d\cdot\mathbf R_\mu(\br_0,\br_0)\cdot\hat{\mathbf n}_d$, without a normalization integral and without the regularization that the spatial QNM norm requires~\cite{Muljarov2010EPL,Sauvan2013PRL,Kristensen2015PRA}. The same FDTD record gives the full Green function~\cite{Kristensen2012OL,Taflove2005,Ge2014OL}, an independent check of the QNM model.

In practice, a single pulse covering the band of interest suffices, applied to the dipole moment to avoid a static field, with the dipole away from high-symmetry points. The analysis window starts after the pulse and can be a fraction of the longest decay time, and the stability of the poles and the fit residual flag where a few-mode description is less accurate (End Matter D, E).

\begin{figure}[t]
\centering
\includegraphics[width=\columnwidth]{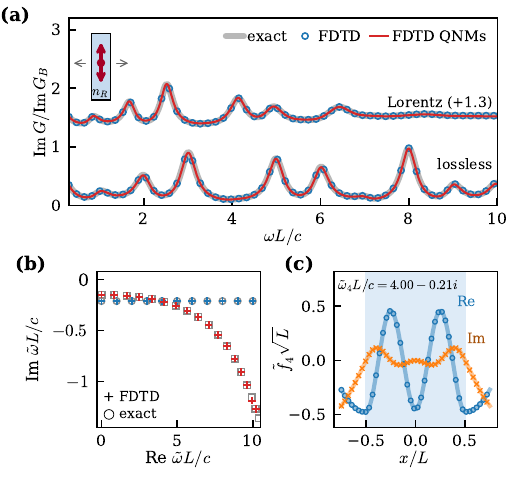}
\caption{One-dimensional dielectric barrier ($n_R=\pi$) with a dipole (inset). (a) Local density of states for a lossless and a Lorentz-dispersive barrier (offset), exact, direct FDTD, and QNM sum from the FDTD poles and residues (no fitting parameters). (b) Poles, exact ($\circ,\square$) and FDTD ($+$). (c) Normalized fourth QNM of the lossless barrier, exact (lines) and from the FDTD residues (symbols).}\label{fig:1d}
\end{figure}

\textit{Benchmarks.}---No parameters are adjusted; the QNM curves are built from poles and residues of the early ringdown alone and compared with the full direct record or with exact results. 
For a dielectric barrier (Fig.~\ref{fig:1d}), lossless or Lorentz-dispersive, the FDTD poles agree with the exact ones to a relative error of $4\times10^{-7}$--$4\times10^{-4}$, set only by the usual numerical dispersion of the Yee grid. The normalized modes agree to better than $1\%$, and the QNM sums reproduce the local density of states to $0.6\%$ of its background value. Two coupled barriers, with 30 supermodes, behave the same way [End Matter D].

\begin{figure}[t]
\centering
\includegraphics[width=\columnwidth]{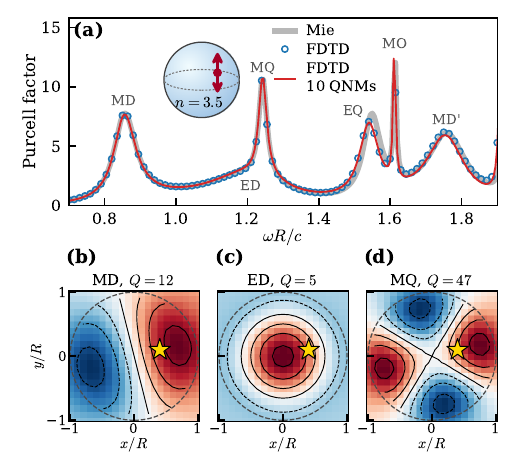}
\caption{Three-dimensional FDTD. Dielectric sphere ($n=3.5$, grid $R/20$) with a $z$-polarized dipole at $(0.4,0.1,0.05)R$. (a) Purcell factor from Mie theory, direct FDTD and 10 QNMs from the same run (no fitting parameters). (b)--(d) Normalized QNMs, ${\rm Re}\,\tilde f_z$ at $z\approx0$ from the FDTD residues (color, from $-1$, blue, to $+1$, red, of the maximum) and exact (contours); star, dipole.}\label{fig:sphere}
\end{figure}

For a dielectric sphere (Fig.~\ref{fig:sphere}), ten QNMs from one FDTD run, with $Q$ from 5 to several hundred, reproduce the direct FDTD Purcell factor to $2.8\%$ of its peak over $0.7\le\omega R/c\le1.9$, and the normalized modes agree with the exact Mie QNMs. Both differ from Mie theory only near the narrowest peaks, e.g., near $\omega R/c\approx1.55$--$1.6$, where the 
\emph{direct FDTD and FDTD-QNM curves agree with each other}. The sphere, built from cubic grid cells (staircased, without conformal meshing), is a slightly different resonator, and the QNM model reproduces the structure actually simulated.

\begin{figure}[t]
\centering
\includegraphics[width=\columnwidth]{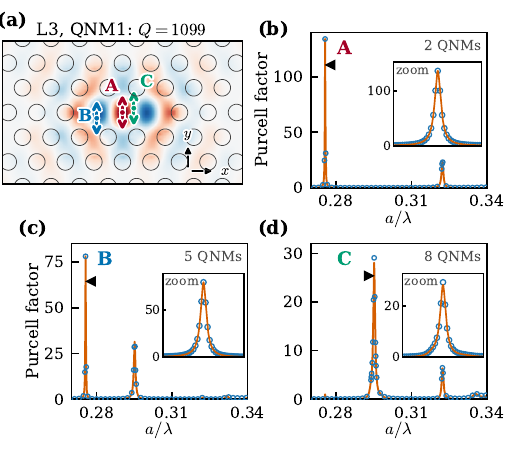}
\caption{Three-dimensional FDTD of an L3 photonic-crystal cavity ($n=3.4$, $t=0.5a$, $r=0.29a$), with $y$-polarized dipoles at the slab center. (a) Normalized fundamental QNM, ${\rm Re}\,\tilde f_y$ in a top view of the slab mid-plane (color scale as in Fig.~\ref{fig:sphere}), with the dipole positions A, B and C. (b)--(d) Purcell factor, direct FDTD (symbols) and QNM model from the first $600\,a/c$ of simulation time of the same run (line; no fitting parameters); insets zoom on the QNM marked by the triangle.}\label{fig:pc}
\end{figure}

\textit{Photonic-crystal cavities.}---For the L3 cavity of Fig.~\ref{fig:pc}~\cite{Akahane2003Nature}, widely
used for quantum-dot cavity QED~\cite{Yoshie2004Nature,Hennessy2007Nature,Englund2007Nature,Faraon2008NatPhys,Nomura2010NatPhys,Sun2016NatNano}
and cavity-enhanced nonlinear optics~\cite{Nozaki2010NatPhoton,Galli2010OE}, the QNMs extracted from the first $600\,a/c$ of simulation time of a single run agree with the direct FDTD Purcell factor to $0.4\%$ of the peak at the center (2 QNMs), $1.0\%$ at B (5 QNMs) and $3.5\%$ at C (8 QNMs), where several low-$Q$ band-edge modes overlap. The fundamental mode ($Q=1099$, decay time $1270\,a/c$) is determined to $2\times10^{-8}$ in $a/\lambda$ and $0.02\%$ in $Q$ from a quarter of a decay time,
and the QNM route needs about one thirteenth of the simulation time of a converged direct run.

\begin{figure}[t]
\centering
\includegraphics[width=\columnwidth]{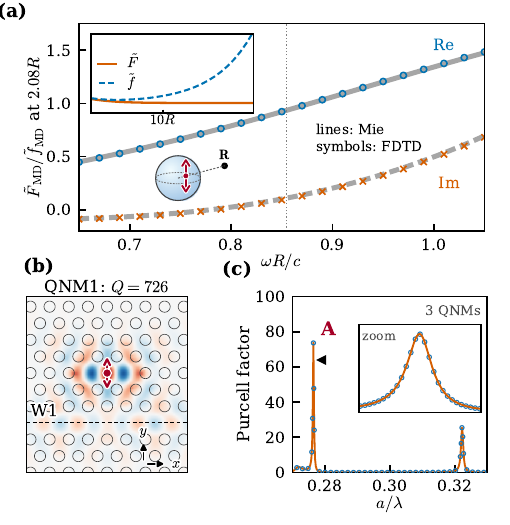}
\caption{Three-dimensional FDTD. (a) Ratio of regularized to bare magnetic-dipole QNM of the sphere at $|\mathbf R|=2.08R$, from the FDTD background run (symbols) and Mie theory (lines); dotted, ${\rm Re}\,\tilde\omega_{\rm MD}$. Inset, $|\mathbf R||\tilde F|$ and $|\mathbf R||\tilde f|$ versus distance. (b),(c) L3 cavity side-coupled to an open W1 waveguide (dashed line; four cladding rows). (b) Normalized fundamental QNM (top view, as in Fig.~\ref{fig:pc}); (c) Purcell factor at the center (A), direct FDTD (symbols) and QNM model (line).}\label{fig:em}
\end{figure}

Remarkably, nothing changes for cavities with arbitrary open channels to infinity, such as waveguide-coupled photonic-crystal cavities~\cite{Lodahl2015RMP,Uppu2020SciAdv,Liu2018NatNano,Martin2025Optica,Kim2020Optica}, where the $\beta$ factor sets the efficiency of on-chip single-photon sources, switches, and spin--photon interfaces.
For an L3 cavity fully coupled to a W1 waveguide that runs into the PML, the QNM grows exponentially along the guide and its spatial normalization diverges~\cite{Kristensen2014OL}.
The residue normalization, which uses only the field at the dipole, is unaffected, and the QNM model reproduces the direct Purcell factor to $0.1\%$ at the peak [Fig.~\ref{fig:em}(b),(c) and End Matter D].

\textit{Regularized QNMs from FDTD.}---The bare QNM grows exponentially with distance because the field farther out left the decaying resonator earlier, when the mode was stronger.
The regularized QNM, required for the commutators and QNM master equations~\cite{Franke2019PRL}, is instead the field radiated at a real frequency by the polarization of the QNM in the resonator, given 
precisely by the Lippmann--Schwinger (Dyson) form~\cite{Ge2014NJP}
\begin{equation}
\tilde{\mathbf F}_\mu(\mathbf R,\omega)=\int_V\bG_B(\mathbf R,\br;\omega)\,\Delta\varepsilon(\br)\,\tilde{\mathbf f}_\mu(\br)\,d\br, \label{eq:Freg}
\end{equation}
where $\bG_B$ is the Green function of a background permittivity $\varepsilon_B$ and $\Delta\varepsilon=\varepsilon-\varepsilon_B$ is confined to a region $V$. For a resonator in a homogeneous medium (the sphere, a finite crystal), $\bG_B$ is the 
homogeneous Green function and $\Delta\varepsilon$ is the whole structure. For structures with infinite parts, $\varepsilon_B$ can contain them (a slab, a perfect photonic crystal, a waveguide), and $\Delta\varepsilon$ is then only the local change that defines the cavity, the usual Dyson perturbation~\cite{MeinersFuchs2026arXiv}. 

Two FDTD steps provide $\tilde{\mathbf F}_\mu$ in either case [End Matter B]. 
First, during the dipole run, a modal projector with the poles fixed records each QNM's ringdown amplitude in every cell of a box around the resonator, giving $\tilde{\mathbf f}_\mu(\br)$ in $V$ [Eq.~\eqref{eq:norm}] without storing the field.
Second, the resonator is replaced by an antenna carrying the polarization current of the QNM: a short run with the background permittivity, driven by $\mathbf J=\Delta\varepsilon\,\tilde{\mathbf f}_\mu\,\dot d(t)$, solves the background wave equation with this source, equivalent to the integral in Eq.~\eqref{eq:Freg}, \emph{for all frequencies and all points at once}, rather than one frequency-domain solution per frequency, giving $\tilde{\mathbf F}_\mu(\mathbf R,\omega)=\mathbf E(\mathbf R,\omega)/d(\omega)$. This is the field of this mode alone, without the dipole's direct field or the other modes, unlike a real-frequency simulation of the full structure; 
crucially, no separate Dyson or near-to-far-field calculation of the QNM is needed.

For the magnetic-dipole (MD) QNM of the sphere, excited by the off-center electric dipole,
 the ratio of regularized to bare mode, known analytically~\cite{Ge2014NJP,Kristensen2020AOP}, is reproduced to $0.8$--$1.4\%$ over the resonance at $1.6$--$2.1R$, and to $1.6\%$ at $5$--$20R$, i.e., $0.7$--$2.7$ free-space resonance wavelengths ($\lambda_{\rm MD}=7.35R$); the regularized mode stays bounded, whereas the bare QNM diverges exponentially with distance [Fig.~\ref{fig:em}(a)].
The two agree at the pole, $\tilde{\mathbf F}_\mu(\mathbf R,\tilde\omega_\mu)=\tilde{\mathbf f}_\mu(\mathbf R)$ (the Lippmann--Schwinger equation), so they share poles and residues and differ only at real frequencies, most for low-$Q$ modes, far from the resonator and off resonance.

\begin{figure}[t]
\centering
\includegraphics[width=\columnwidth]{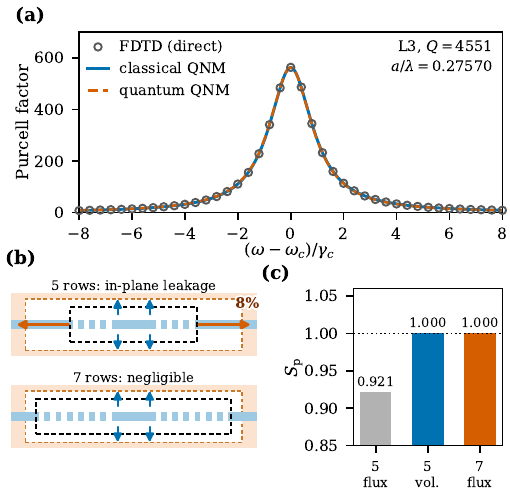}
\caption{Three-dimensional FDTD. Classical versus quantum Purcell factor, L3 cavity with seven rows and nine holes per side ($Q=4551$). (a) Direct FDTD, classical single-QNM, and quantum (bad-cavity limit) with $S_{\rm p}$ computed from the FDTD regularized mode; no parameters are adjusted. (b) Loss channels; with five rows, $8\%$ leaks in-plane into the PML; dashed, integration box. 
(c) $S_{\rm p}$ for five rows (flux through top and bottom, free-space background; energy norm over the box, $|z|\le0.7a$) and seven rows (same flux).}\label{fig:quantum}
\end{figure}

For the L3 cavity of Fig.~\ref{fig:quantum}, the bare mode diverges only beyond $1/|{\rm Im}\,\tilde k|\approx5\times10^3a$ (about $2$~mm for $a=400$~nm), so the two are interchangeable at practical emitter positions, but the quantized theory still requires $\tilde{\mathbf F}_\mu$.

\textit{QNM commutator and quantum Purcell factor.}---The QNM operators obey $[\hat a_\mu,\hat a_\eta^\dagger]=S_{\mu\eta}$, which defines the photon operators from which Fock states, master equations and input--output relations follow, with~\cite{Franke2019PRL}
\begin{equation}
S_{\mu\eta}=\int_0^\infty\!d\omega\,\frac{2A_\mu(\omega)A_\eta^*(\omega)}{\pi\sqrt{\omega_\mu\omega_\eta}}\big[S^{\rm nrad}_{\mu\eta}(\omega)+S^{\rm rad}_{\mu\eta}(\omega)\big], \label{eq:S}
\end{equation}
where $S^{\rm nrad}_{\mu\eta}(\omega)=\int_V\varepsilon_I(\br,\omega)\,\tilde{\mathbf f}_\mu(\br)\cdot\tilde{\mathbf f}_\eta^*(\br)\,d\br$ accounts for absorption and
\begin{equation}
S^{\rm rad}_{\mu\eta}=\frac{c^2}{2i\omega^2}\oint d\mathbf A\cdot[\tilde{\mathbf F}_\mu\times(\nabla\times\tilde{\mathbf F}_\eta^*)-\tilde{\mathbf F}_\eta^*\times(\nabla\times\tilde{\mathbf F}_\mu)] \label{eq:Srad}
\end{equation}
accounts for radiation through a surface around $V$, with $d\mathbf A$ pointing into $V$. Physically, $S_{\mu\mu}$ is the energy that the normalized mode loses during its lifetime;
by energy balance this equals its stored energy, so $S_{\mu\mu}\simeq1$ for a single dominant mode, even at low $Q$, since the $O(1/Q)$ corrections are imaginary at leading order (End Matter C), a sharp test of the regularized fields.
Since the weight $|A_\mu|^2$ confines the integrand to the resonance, we use the pole form,
$S_{{\rm p},\mu}=Q_\mu\big[S^{\rm nrad}_{\mu\mu}(\omega_\mu)+S^{\rm rad}_{\mu\mu}(\omega_\mu)\big]$, where $Q_\mu=\omega_\mu/2\gamma_\mu$
is the integral of the Lorentzian weight, written $S_{\rm p}$ for a single dominant mode. This leading term needs the model only across the resonance, where a few-mode theory is accurate~\cite{Ren2020PRB}.

Because $S^{\rm rad}$ is a flux, in a lossless background it does not depend on the surface,
and its contributions through the output channels add up to $S_{\rm p}$. In previous quantized-QNM calculations, Eq.~\eqref{eq:Srad} could \emph{only} be evaluated in the far field, because near-field surfaces gave non-convergent, even negative, values~\cite{Franke2020PRRb}.
Since $\tilde{\mathbf F}_\mu$ is a full-wave, real-frequency solution of the background problem, the time-averaged flux is conserved, and evanescent near fields, which carry only reactive power~\cite{Liberal2019PRA}, drop out. We find the same value on any enclosing surface, from just outside the resonator to the far field: $0.0860$ on spheres of radius $1.3R$, $1.6R$ and $3R$ for the sphere, and identical values, to $10^{-4}$, on nested boxes that cut through the photonic crystal. This removes the far-field step altogether, 
{a major practical simplification}.
At the complex pole and on the resonator surface it reduces to the energy norm, $S_{\rm p}{=}\int_V\varepsilon(\br)|\tilde{\mathbf f}_\mu(\br)|^2d\br\,[1+O(1/Q)]$ for non-dispersive media, obtained from the projector alone, since the decaying mode radiates its stored energy [Poynting's theorem, End Matter C], provided $V$, which may extend beyond $\Delta\varepsilon$, contains essentially all the mode energy. For the low-$Q$ magnetic-dipole QNM of the sphere ($Q\approx11.5$), the flux gives $S_{\rm p}=0.990$ ($1/Q^2\approx0.008$); the energy norm ($0.97$--$0.98$) depends on $V$ at $O(1/Q)$, and for the high-$Q$ cavity below both give $1.000$.

For the L3 cavity of Fig.~\ref{fig:quantum}, with seven rows and nine holes per side ($Q=4551$), the free-space flux of the FDTD regularized mode gives $S_{\rm p}=1.0004$. With this computed value, and no adjustable parameters, the quantized QNM theory in the bad-cavity limit~\cite{Franke2019PRL} gives a Purcell factor that agrees with the direct FDTD result to $0.4\%$ of the peak ($562.9$ versus $563.5$), and with the classical single-QNM result to $0.1\%$. 

The flux also resolves the loss channels; with five rows, top and bottom give $0.921$, whereas the energy norm, which counts all channels, gives $1.000$. The remaining $8\%$ leaks in-plane through the finite crystal into the PML, which a regularized field built with the free-space $\bG_0$ cannot carry. When the background run includes the crystal itself (only the cavity defect as $\Delta\varepsilon$), the flux through any enclosing box gives $S_{\rm p}=1.0035$, about $0.92$ in radiation and $0.08$ in-plane [End Matter C]. With seven rows it is negligible. The energy norm needs $V$ to include the evanescent tails above and below the slab ($0.986$ for $|z|\le0.35a$, $1.000$ for $|z|\ge0.7a$).

More generally, when the background contains the infinite parts (substrates, slabs, waveguides), the flux through any surface enclosing the resonator splits into output channels, giving $\beta$ factors and input--output couplings~\cite{MeinersFuchs2026arXiv}. For the L3 cavity coupled to the open W1 [Fig.~\ref{fig:em}(b),(c)], with crystal and guide in the background run, the flux gives $S_{\rm p}=0.992$, of which $0.70$ flows into the guide. This $\beta$ factor, from the regularized QNM with no adjustable parameters, agrees with $\beta=1-Q/Q_0=0.71$ from the poles with and without the guide ($Q=726$, $Q_0=2507$) [End Matter C]. The same fields also give the retarded coupling of distant cavities~\cite{CoupledQNM2026PRAL}.

\textit{Conclusions.}---Ordinary FDTD simulations provide the complete QNM description of open cavities; poles and normalized modes from one dipole run, regularized QNMs at all frequencies from two background runs per mode, and the QNM commutators of the quantized theory, without frequency-domain solvers, normalization integrals, or separate Dyson and near-to-far-field calculations. Each step is verified against exact results (Table~\ref{tab:summary}) and applied to high-$Q$ and waveguide-coupled photonic-crystal cavities. As a post-processing of standard simulations, the method works with any FDTD engine~\cite{Oskooi2010CPC,LumericalFindresonances,Tidy3D} and scales with it, opening quantized QNM theory to large three-dimensional structures, with waveguides, substrates and many emitters, and to the broadband and ultrastrong-coupling regimes, where the bath is needed as a function of frequency~\cite{Medina2021PRL,Gustin2025PRL,Gustin2026LSA,BenAsher2026}.

Natural next steps include disordered photonic-crystal waveguides, whose many localized modes are hard to find with frequency-domain methods but appear directly in a few dipole runs, with filter diagonalization~\cite{Mandelshtam1997JCP} for closely spaced poles, and their waveguide $\beta$ factors; coupled cavities with retardation; metallic and hybrid resonators; time-modulated (Floquet) resonators~\cite{Sun2026PRL}; and amplifying media, for QNM theories of gain--loss resonators and amplifiers~\cite{Ren2021PRX,Franke2021PRL}. Because it rests on the most widely used simulation tool in the field, the approach can make rigorous open-cavity quantum optics a routine part of nanophotonic design.

\begin{acknowledgments}
This work was supported by the Natural Sciences and Engineering Research Council of Canada (NSERC) and Queen's University, Canada.
We thank Philip Kristensen 
for early discussions
about potentially implementing complex frequency integrals in time-dependent codes, and
Robert Meiners Fuchs and Marten Richter for discussions %
on regularized QNMs and quantized QNMs in arbitrary structures.
We also thank Marten Richter for
useful comments on the manuscript.
\end{acknowledgments}

\bibliography{fdtd_qnm}

\clearpage
\section*{End Matter}

\textit{A. Harmonic inversion: contour integral and matrix-pencil method.}---With $\varepsilon_0=1$, a dipole $\mathbf d(t)$ at $\br_0$ radiates
\begin{equation}
\mathbf E(\br,t)=\frac{1}{2\pi}\int_{-\infty}^{\infty}d\omega\,e^{-i\omega t}\,\bG(\br,\br_0;\omega)\cdot\mathbf d(\omega). \label{eq:Et}
\end{equation}
Once the source has switched off ($t>t_{\rm off}$, in practice $t_0+8\tau$ for a Gaussian pulse of width $\tau$), $e^{-i\omega t}$ decays in the lower half-plane and the contour can be closed there. The Green function is analytic apart from the QNM poles $\tilde\omega_\mu$~\cite{Leung1994PRA,Lalanne2018LPR,Kristensen2020AOP} (with their partners $-\tilde\omega_\mu^*$, and, for dispersive media, the material poles), so that
\begin{align}
\mathbf E(\br,t)&=-i\sum_\mu \mathbf R_\mu(\br,\br_0)\cdot\mathbf d(\tilde\omega_\mu)\,e^{-i\tilde\omega_\mu t}, \label{eq:ringdown}\\
\mathbf R_\mu(\br,\br_0)&=\frac{1}{2\pi i}\oint_{C_\mu}\!\bG(\br,\br_0;\omega)\,d\omega, \label{eq:residue}
\end{align}
where $C_\mu$ encircles $\tilde\omega_\mu$ counterclockwise, plus a non-resonant contribution that is negligible within the analysis window. The ringdown is thus a sum of QNM residues, $E_j(t)=\sum_\mu c_{\mu j}e^{-i\tilde\omega_\mu t}$ with $c_{\mu j}=-i\,d(\tilde\omega_\mu)\,\hat{\mathbf n}_j\cdot\mathbf R_\mu(\br_j,\br_0)\cdot\hat{\mathbf n}_d$; with $\mathbf R_\mu=-(\tilde\omega_\mu/2)\tilde{\mathbf f}_\mu\tilde{\mathbf f}_\mu$, this gives Eq.~\eqref{eq:norm}.

The discrete counterpart works on the samples $y_k=E_j(t_k)=\sum_\mu a_\mu z_\mu^k$, at $t_k=t_s+k\Delta t$, with $z_\mu=e^{-i\tilde\omega_\mu\Delta t}$ and $a_\mu=c_{\mu j}e^{-i\tilde\omega_\mu t_s}$. Their $z$ transform, $Y(z)=\sum_k y_kz^{-k-1}=\sum_\mu a_\mu/(z-z_\mu)$, has the same poles, and the samples are its contour moments, $y_k=(2\pi i)^{-1}\oint z^kY(z)\,dz$, around all $z_\mu$. 
We arrange the samples in two Hankel matrices, $(\mathsf H_0)_{kl}=y_{k+l}$ and $(\mathsf H_1)_{kl}=y_{k+l+1}$, the second shifted by one time step. Each QNM contributes a rank-one term, so $\mathsf H_0=V^{T}AV$ and $\mathsf H_1=V^{T}AZV$, with the Vandermonde matrix $V_{\mu k}=z_\mu^k$, $A={\rm diag}(a_\mu)$ and $Z={\rm diag}(z_\mu)$. The one-step shift multiplies each mode by its $z_\mu$, so the $z_\mu$ are the eigenvalues of the pencil $\mathsf H_1\mathbf v=z\,\mathsf H_0\mathbf v$. This is the matrix-pencil method~\cite{Hua1990IEEE,Sarkar1995APM}, and since the samples are the contour moments of $Y(z)$, it is the discrete analogue of contour-integral eigensolvers (Riesz projections)~\cite{Beyn2012LAA}. In practice, we stack the Hankel matrices of several monitors and take their singular values. The number of modes $M$ is the number above the noise floor, and the eigenvalue problem is solved in the $M$-dimensional subspace of the dominant singular vectors. Physical poles stay fixed when $M$ and the time window are varied, whereas noise poles wander. The amplitudes then follow by least squares with the poles fixed, and the residual of this fit is a built-in quality check.

\textit{B. Modal projector and FDTD Dyson solver.}---With the poles fixed, the least-squares solution of $E(\br,t_k)=\sum_\mu\mathsf B_{k\mu}c_\mu(\br)$ is a weighted sum of the field samples,
\begin{equation}
c_\mu(\br)=\sum_kW_{\mu k}E(\br,t_k),\qquad W=(\mathsf B^\dagger\mathsf B)^{-1}\mathsf B^\dagger, \label{eq:proj}
\end{equation}
where $\mathsf B_{k\mu}=e^{-i\tilde\omega_\mu t_k}$ and $\mu$ runs over the poles and their partners $-\tilde\omega_\mu^*$ (the recorded field is real).
Accumulating Eq.~\eqref{eq:proj} during the run gives $c_\mu(\br)$ in every cell of a box enclosing $\Delta\varepsilon$ at the cost of one complex array per mode and field component, and $\tilde{\mathbf f}_\mu(\br)=\tilde f_\mu(\br_0)\,\mathbf c_\mu(\br)/c_\mu(\br_0)$, since $c_\mu\propto R_\mu$ [Eq.~\eqref{eq:ringdown}]. For the sphere, the projector agrees with the point fit at the source to $0.2\%$ for the magnetic-dipole (MD), $0.4\%$ for the electric-dipole and $0.01\%$ for the magnetic-quadrupole QNM.

In the background run, the polarization current $\mathbf J(\br,t)=\Delta\varepsilon(\br)\tilde{\mathbf f}_\mu(\br)\dot d(t)$ radiates $\mathbf E(\mathbf R,\omega)=d(\omega)\int\bG_B(\mathbf R,\br;\omega)\Delta\varepsilon(\br)\tilde{\mathbf f}_\mu(\br)d\br$, so that $\tilde{\mathbf F}_\mu=\mathbf E/d$ [Eq.~\eqref{eq:Freg}] at all frequencies and positions of the run. Since FDTD fields are real and $\tilde{\mathbf f}_\mu$ is complex, 
we use 
two separate runs, and by linearity $\tilde{\mathbf F}_\mu=[\mathbf E'(\omega)+i\,\mathbf E''(\omega)]/d(\omega)$ from their outputs.
 For a homogeneous background, Eq.~\eqref{eq:Freg} can also be summed directly over the grid cells with the analytic $\bG_B$, which reproduces the background run to $0.5\%$ and reaches any distance [Fig.~\ref{fig:em}(a)].

\textit{C. Flux and volume forms of the commutator.}---At the pole, $\omega=\tilde\omega_\mu$, and on the surface $S_V$ of $V$, $\tilde{\mathbf F}_\mu=\tilde{\mathbf f}_\mu$; inside $V$, the QNM obeys $\nabla\times\nabla\times\tilde{\mathbf f}_\mu=(\tilde\omega_\mu^2/c^2)\varepsilon(\br,\tilde\omega_\mu)\tilde{\mathbf f}_\mu$, so that $\nabla\cdot[\tilde{\mathbf f}_\mu^*\times(\nabla\times\tilde{\mathbf f}_\mu)-\tilde{\mathbf f}_\mu\times(\nabla\times\tilde{\mathbf f}_\mu^*)]=-(2i/c^2)\,{\rm Im}[\tilde\omega_\mu^2\varepsilon]\,|\tilde{\mathbf f}_\mu|^2$. The divergence theorem then turns Eq.~\eqref{eq:Srad} into
\begin{equation}
S^{\rm rad}_{\mu\mu}(\tilde\omega_\mu)=-\frac{1}{\tilde\omega_\mu^2}\int_V{\rm Im}\big[\tilde\omega_\mu^2\varepsilon(\br,\tilde\omega_\mu)\big]|\tilde{\mathbf f}_\mu(\br)|^2d\br. \label{eq:Sradvol}
\end{equation}

This is Poynting's theorem for the decaying mode; the power leaving $V$ is drawn from the stored energy, so $S^{\rm rad}$ takes the volume form of $S^{\rm nrad}$, nonzero for real $\varepsilon$ through the decay, ${\rm Im}\,\tilde\omega_\mu^2=-2\omega_\mu\gamma_\mu$. For a non-dispersive $\varepsilon$ this gives exactly $Q_\mu S^{\rm rad}_{\mu\mu}(\tilde\omega_\mu)=(\omega_\mu^2/\tilde\omega_\mu^2)\int_V\varepsilon(\br)|\tilde{\mathbf f}_\mu(\br)|^2d\br$, the energy norm up to a factor $\omega_\mu^2/\tilde\omega_\mu^2 \simeq 1+i/Q$; evaluating at $\omega_\mu$ rather than at the pole adds $i\gamma_\mu\,dS^{\rm rad}/d\omega$. Both are imaginary at first order, so $S_{\rm p}-1=O(1/Q^2)$; the energy norm is near unity as $\tilde{\mathbf f}_\mu$ is nearly real in $V$. For dispersive media, expanding $\varepsilon(\tilde\omega)$ about $\omega_\mu$, the absorptive part cancels $Q\,S^{\rm nrad}$ to first order in $\gamma_\mu/\omega_\mu$, and $S_{\rm p}\simeq\int_V[\varepsilon_R+(\omega_\mu/2)\partial_\omega\varepsilon_R]|\tilde{\mathbf f}_\mu|^2d\br$, a dispersive energy norm.

\textit{Structured background.} For a structured background, $\varepsilon_B$ includes the parts of the structure that extend to infinity, here the photonic-crystal slab and the W1 guide, which run into the PML, so that $\Delta\varepsilon$ is confined to the cavity defect and the QNM is needed only in a small projector box around it.
The fields $\tilde{\mathbf E}$ and $\tilde{\mathbf H}$ at $\omega_\mu$ are accumulated by discrete Fourier transform on the faces of closed boxes, and $S^{\rm rad}=\omega^{-1}\oint{\rm Re}(\tilde{\mathbf F}^*\times\tilde{\mathbf H}_F)\cdot\hat{\mathbf n}\,dA$ (outward normal). 
A pulse centered at $\omega_\mu$ with a narrow bandwidth keeps the runs short by avoiding the slow band-edge modes of the background crystal.

For the five-row L3 ($Q=3975$), two nested boxes give $S_{\rm p}=1.0035$ (identical to $10^{-4}$); resolved in height, the side-face flux separates oblique radiation from in-plane leakage in the slab ($\approx0.08$--$0.10$). For the waveguide-coupled L3 ($Q=726$), $S_{\rm p}=0.992$ on both boxes, with $0.70\pm0.02$ through the guide cross-sections (depending on the guide window), $0.11$ through top and bottom, and the rest radiated obliquely.

\begin{figure}[t]
\centering
\includegraphics[width=0.96\columnwidth]{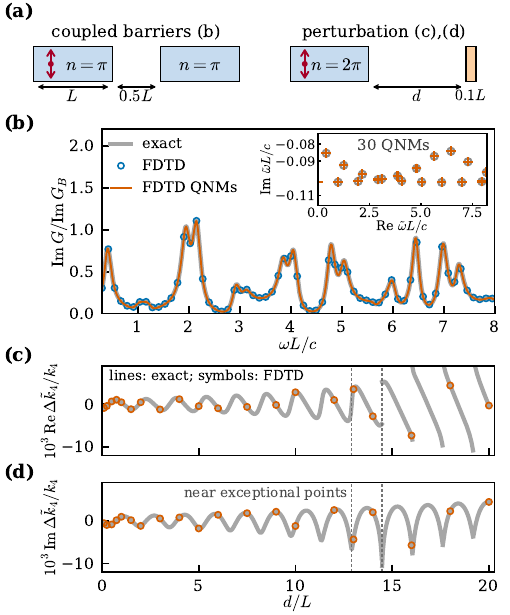}
\caption{One-dimensional examples. (a) Geometries, with dipoles. (b) Local density of states at the dipole for two identical barriers ($n=\pi$, width $L$, gap $0.5L$), exact, from direct FDTD and from the sum of FDTD QNMs; the inset shows the 30 QNMs of the coupled system in the complex plane, exact (circles) and FDTD ($+$), which come in close bonding/antibonding pairs (supermodes) formed by the hybridized QNMs of the two barriers. (c),(d) Shift of QNM4 of a barrier ($n=2\pi$) caused by a weak thin layer (width $0.1L$, strength $\delta=0.01$) at distance $d$, exact (lines) and from FDTD, using the difference of two runs (symbols). Dashed lines mark near-exceptional-point encounters with modes of the gap.}\label{fig:em2}
\end{figure}

\textit{D. Further examples.}---\textit{Coupled resonators and perturbations} [Fig.~\ref{fig:em2}(b)--(d)]. For two coupled barriers, one 
FDTD run resolves all 30 QNMs, in close bonding/antibonding pairs, with relative pole errors up to $4\times10^{-4}$ and the local density of states to $0.7\%$. For a weakly perturbed barrier, the pole shift obtained from two runs follows the exact result to $10^{-7}$--$10^{-5}$ in units of ${\rm Re}\,\tilde k_4$, 
including the encounters with modes of the gap near exceptional points ($d\approx12.91L$ and $14.48L$). There, a perturbation theory built on the unperturbed QNMs needs many modes and their regularized fields~\cite{Franke2023PRA}, whereas the FDTD gives the perturbed poles directly.

\textit{Cavity coupled to an open waveguide.} With the W1 running into the PML (four cladding rows), spatial normalizations are difficult. Surface-term forms~\cite{Muljarov2010EPL,Kristensen2015PRA} assume a homogeneous exterior, the PML form~\cite{Sauvan2013PRL} needs $\mathbf E$, $\mathbf H$ and the PML tensors over the whole domain, and the waveguide case needs a dedicated treatment~\cite{Kristensen2014OL}. The residue normalization needs none of these and applies unchanged. In Fig.~\ref{fig:em}(b),(c), the QNM model reproduces the direct Purcell peaks, $73.8$ versus $73.7$ at the center (3 QNMs) and $41.0$ versus $41.3$ off-center (7 QNMs); at a third position ($19.5$ versus $20.9$) the dominant mode lies near the W1 band edge, where the guided continuum appears as a cluster of low-$Q$ poles, consistent with the largest fit residual. The guide lowers $Q$ from $Q_0=2507$ to $726$ (End Matter C).

\begin{table}[b]
\caption{Summary of the tests. Poles: maximum relative error $|\Delta\tilde\omega|/|\tilde\omega|$ against exact results. Response: maximum deviation of the QNM model from the direct FDTD (or exact) result over the band shown, as a fraction of the peak.}\label{tab:summary}
\scriptsize
\begin{ruledtabular}
\setlength{\tabcolsep}{3pt}
\begin{tabular}{lccc}
system & QNMs & poles & response \\ \hline
1D barrier (lossless/Lorentz) & 11/20 & $\le4\!\times\!10^{-4}$ & $0.6\%$ \\
1D, two barriers & 30 & $\le4\!\times\!10^{-4}$ & $0.7\%$ \\
sphere ($R/20$) & 10 & grid-limited & $2.8\%$ \\
L3, A/B/C & 2/5/8 & $2\!\times\!10^{-8}$$^{a}$ & $0.4/1.0/3.5\%$ \\
L3 + open W1, A/B/C & 3/7/8 & --- & $1.1/2.4/9.4\%^{b}$ \\
regularized MD mode & 1 & --- & $0.8$--$1.6\%^{c}$ \\
$S_{\rm p}$: MD; L3 (7 rows) & 1 & --- & $0.990$; $1.0004$ \\
quantum Purcell, L3 & 1 & --- & $0.4\%$ \\
\end{tabular}
\end{ruledtabular}
\raggedright $^{a}$ Convergence with the analysis window (no exact result). $^{b}$ C: dominant mode near the W1 band edge. $^{c}$ ratio to the exact (Mie) result, $1.6R$ to $20R$ ($0.2$--$2.7\,\lambda_{\rm MD}$).
\end{table}

\textit{E. FDTD implementation and parameters.}---We use an in-house Python FDTD code (Yee scheme, Numba-accelerated), with convolutional PMLs (cubic grading), Courant number $0.95$, and sub-pixel averaging of $\varepsilon$ over $3^3$ sub-cells, without conformal meshing. The dipole moment is $d(t)=\sin(\omega_ct)\,e^{-(t-t_0)^2/2\tau^2}$, one pulse per simulation. For the 1D barriers, $\Delta x=L/400$ and $\tau=0.3L/c$. The sphere ($n=3.5$) uses a grid of $R/20$ in a cubic domain of half-width $3.2R$ with $1R$ of PML, with $\omega_cR/c=1.3$ and $\tau=2.5R/c$. The photonic-crystal slabs ($n=3.4$, thickness $0.5a$, $r=0.29a$) use a grid of $a/10$ and a $1a$ PML. The L3 of Fig.~\ref{fig:pc} has $5$ holes and $3$ rows on each side, with $\omega_ca/c=1.85$, $\tau=3a/c$ and a direct record of $8000a/c$; the L3 of Fig.~\ref{fig:quantum} has $9$ holes and $7$ rows, with $1.65$, $6a/c$ and $12000a/c$; and the waveguide-coupled L3 has $5$ holes and $7$ rows with the W1 in the third row, with $1.85$, $3a/c$ and $7000a/c$. Background runs use $\tau=3$, or $40$ when structured.

\end{document}